\documentclass[intlimits,twoside,a4paper]{article}

\usepackage[utf8]{inputenc}

\usepackage[]{cmpj3}
\issue{2026}{29}{4}{43601}
\doinumber{10.5488/CMP.29.43601}

\newcommand{\kB}{k_{\rm B}}

\newcommand{\dd}{\mathrm{d}}

\newcommand{\HS}{\rm HS}

\newcommand{\LJ}{\rm LJ}

\title[Fully molecular-based equation of state of simple fluids for application]
{Fully molecular-based equation of state of simple fluids for application: an unfinished theoretical challenge\thanks{Paper dedicated to A. Trokhymchuk on the occasion of his 70th birthday}}
\author[I. Nezbeda]{I. Nezbeda\orcid{0000-0003-1882-0587}}
\address{
Faculty of Science, J. E. Purkinje University,
 400 96 \'{U}st\'{\i} nad Labem, Czech Republic}


\date{Received 12 September 2026; revised 16 September 2026; accepted 6 October 2026; published 30~December~2026}

\begin{document}
	
	\maketitle
	
	\begin{abstract}

Despite the considerable effort devoted to deriving an equation of state for the Lennard–Jones fluid, no {\it accurate} and at the same time practically {\it applicable}—that is, relatively simple—first-principles equation has yet been developed.
The perturbation expansions require numerically demanding correction terms to achieve a satisfactory accuracy.
To reduce the dominant contribution of the attractive interactions while maintaining the simplicity, short-range potentials incorporating part of the attractive interaction are considered.
Simulations with different switching ranges have been performed, with the main focus on the differences in energy and pressure between the reference and full models. These differences appear to be very simple functions of density, suggesting that they can be estimated accurately with relatively little effort. At the same time, they remain sufficiently simple to be amenable to theoretical treatment, which may ultimately lead to a fully theoretical and relatively simple perturbation equation of state for the thermodynamic properties of the Lennard-Jones fluid.

\printkeywords

\end{abstract}

\section{Introduction}

More than a century and a half has elapsed since the publication of the first molecular-based equation of state for fluids, now known as the van der Waals (vdW) equation. The equation provided a qualitatively correct description of the fluid phase, including the liquid–gas phase transition and the existence of a critical point \cite{vdW-thesis}. van der Waals believed in the existence of molecules as real material objects \cite{Rowlinson} and, using simple physical arguments, derived an equation that nowadays forms the basis of a large family of (semi)empirical cubic or, more generally, augmented equations of state \cite{cubic} widely used in chemical engineering. It nevertheless took almost a century for the equation to gain a broad acceptance within the scientific community. Molecular simulations performed in the late 1970s and early 1980s subsequently revealed the importance of intermolecular interactions for fluid structure and made it possible to derive the vdW equation using the tools of statistical mechanics \cite{BHrev}. More specifically, molecular simulations showed that it is primarily the range of intermolecular interactions, rather than their strength, that determines the structural properties of fluids \cite{Andersen}.

Molecular studies of fluids generally pursue two complementary goals: (i) to identify the molecular mechanisms governing the fluid behavior and, based on this understanding, (ii) to develop practical theories and equations capable of describing that behavior. The first goal concerns the development of physical comprehension, whereas the second addresses the practical usefulness of the resulting theoretical description. Among the various theoretical approaches available, perturbation theory is particularly well suited to the latter goal.

A crucial step in perturbation theory is the choice of the reference system. As indicated by simulation studies, the structure of fluids is dominated by strong short-range interactions, which, for nonassociating fluids, are primarily of a repulsive nature.

A widely used realistic model of such fluids is the Lennard–Jones (LJ) potential, which is considered throughout this paper. In accordance with the simulation findings, the short-range purely repulsive part of the LJ potential, denoted here as rLJ, can be chosen as the reference model. The next step is then to develop a theory for the rLJ fluid. Making use of (i) the similarity between the structures of the rLJ and hard-sphere (HS) fluids and (ii) the availability of accurate and at the same time simple results for the HS fluid, the properties of the rLJ fluid can be approximated by those of the HS fluid. Consequently, the resulting theoretical equations of state take the form of perturbed hard-sphere equations.

van Westen and Gross \cite{Gross-LJ} carried out a detailed study of perturbation theory for the LJ fluid with the HS reference potential and evaluated numerically the first four perturbation terms. Although a systematic improvement with increasing order of the expansion was observed, the accuracy of the calculated thermodynamic properties, particularly those related to energy such as the heat capacity, remained unsatisfactory. Large discrepancies were also found in the low-density region and under conditions close to the critical point, precisely where the assumed structural similarity begins to break down. This illustrates a fundamental limitation of the approach: similarity in structure does not necessarily imply similarity in thermodynamic properties.

To summarize, despite decades of effort devoted to deriving accurate and practically useful theoretical equations for the thermodynamic properties of realistic simple fluids, such as the LJ fluid, this goal has not yet been fully achieved.

One possible route toward improving the applicability of perturbation theories is therefore to abandon the purely repulsive reference system, and hence the perturbed HS model, and incorporate at least part of the attractive interactions into the reference system. This idea, however, is not new. The importance of the first coordination shell for estimating fluid properties has long been recognized for associating fluids \cite{UniView}, while its relevance to simple fluids was demonstrated about fifteen years ago by Toxvaerd and Dyre \cite{Toxward} and even earlier by Melnyk et al. \cite{Melnyk} and Berthier and Tarjus \cite{Tarjus}. By varying the interaction range using a shifted-force cutoff, Toxvaerd and Dyre \cite{Toxward} examined the validity of the mean-field approximation and concluded that ``including all interactions from the particles within the first coordination shell is all that matters for getting the correct physics''.

Several approaches can be used to construct such short-range models (srLJ) from the parent LJ fluid. The simplest is to truncate the potential directly at a specified particle–particle separation, $R_{\rm core}$, thereby separating the potential into reference and perturbation contributions. Alternatively, the original potential can be smoothly switched to zero beyond $R_{\rm core}$ over the interval $(R_{\rm core},R_{\rm range})$. The latter approach was apparently first employed in a number of studies of associating fluids to incorporate hydrogen bonding~\cite{KN1,KN2} and can be conveniently applied to the LJ fluid as well.

Another approach to constructing a short-range LJ model was proposed by Trokhymchuk and coworkers \cite{Andrij1,Andrij2,Andrij3}. Their method exploits the flexibility of the Yukawa potential and the availability of a number of analytical results for it \cite{Yukawa}. They constructed an srLJ potential by approximating its attractive part beyond a specified value of $R_{\rm core}$ by a Yukawa potential.

In the present work, we argue that the most physically meaningful choice of $R_{\rm core}$ is the position of the potential minimum, $R_{\rm core}=R_{\rm min}$. This choice should also make it possible to apply the available perturbation theories. To examine the effect of attractive interactions on the thermodynamic properties of the resulting short-range fluid, we perform a series of simulations for several values of the interaction-range parameter $R_{\rm range}$. The internal energy and pressure are used as the principal criteria for assessing the suitability of the resulting short-range reference systems. Our primary focus is on the differences between the reference- and full-model values, which indicate how much of the thermodynamic behavior can be captured by the reference system alone.

The next section provides the theoretical background, followed by the simulation results for the short-range LJ fluids considered here. A summary and conclusions, together with a discussion of possible future developments --- most importantly, the use of the short-range LJ fluid as a basis for developing a theory for the full LJ fluid --- are presented in the final section.
\newpage

\section{Theoretical background}

In general, perturbation theory for fluids is based on the assumption that the potential energy, $U$, of the system can be separated into two parts,
\begin{equation}
U = U_0 + U_p,
\end{equation}
where $U_0$ denotes the reference system and $U_p$ is the perturbation. Within statistical thermodynamics, the Helmholtz free energy, $A$, can then be expressed as
\begin{eqnarray}
\exp[-\beta A]
&=&(N!)^{-1}\lambda^{-3N}\int\dots\int
\exp[-\beta(U_0+U_p)]\dd{\bf 1}\dots\dd{\bf N} \\
&=&(N!)^{-1}\lambda^{-3N}\int\dots\int
\exp[-\beta U_0]
\left(1-\beta U_p+\frac{1}{2}\beta^2U_p^2+\dots\right)
\dd{\bf 1}\dots\dd{\bf N},
\end{eqnarray}
where $\beta=1/\kB T$, $\kB$ is Boltzmann's constant, $T$ is the temperature, $\lambda$ is the de Broglie wavelength, $N$~is the total number of particles, and ${\bf i}$ denotes the generalized coordinates of particle $i$.

The free energy can therefore be written explicitly as
\begin{eqnarray}
\beta (A-A_0)
&=&-\ln\left[
\left\langle
1-\beta U_p+\frac{1}{2}\beta^2U_p^2+\dots
\right\rangle_0
\right] 
=\beta\langle U_p\rangle_0
-\frac{\beta^2}{2}
\left(
\langle U_p^2\rangle_0-\langle U_p\rangle_0^2
\right)+\dots ,
\label{Fexp}
\end{eqnarray}
where the angle brackets denote ensemble averages over the reference system.

In the following, we consider only systems with pairwise additive interactions,
\begin{equation}
U=\sum_{i<j}u({\bf i},{\bf j}),
\end{equation}
so that the pair potential can be decomposed as
\begin{equation}
u({\bf 1},{\bf 2})
=u_0({\bf 1},{\bf 2})+u_p({\bf 1},{\bf 2}).
\end{equation}
For such systems, complete information about the equilibrium structure is contained in the pair correlation function $g(\bf 1,\bf 2)$. For simple fluids, this function depends only on the particle--particle separation, so that
$g({\bf 1},{\bf 2})=g(r)$.
The general expressions for the equation of state, expressed in terms of the compressibility factor $z$, and for the energy $E$, then take the form
\begin{equation}
z\equiv \frac{PV}{N\kB T}
=1-\frac{2\piup\rho}{3\kB T}
\int_0^{+\infty}
\frac{\dd u(r)}{\dd r}g(r)r^3\dd r
\label{EoS}
\end{equation}
and
\begin{equation}
E=\frac{3}{2}N\kB T
+2\piup N\rho
\int_0^{+\infty}u(r)g(r)r^2\dd r .
\label{Egen}
\end{equation}

The above equations do not, by themselves, provide a clear guidance on how the reference system should be chosen or which physical criteria should govern this choice. An alternative to expanding the free energy is to expand the pair correlation function itself \cite{BHrev}.
\begin{equation}
g=g_0+g_p
=g_0+\beta\epsilon g^{(1)}+\dots ,
\label{gexpans}
\end{equation}
where $\epsilon$ sets the energy scale. This formulation provides a more direct physical insight into the perturbation expansion.
Substitution of the corresponding expansions into equations~(\ref{EoS}) and (\ref{Egen}) gives, to the lowest order
\begin{eqnarray}
z
&=&1-\frac{2\piup\rho}{3\kB T}
\int_0^{\infty}
\left[
\frac{\dd u_0(r)}{\dd r}
+\frac{\dd u_p(r)}{\dd r}
\right]
\left[g_0(r)+\dots\right]r^3\dd r
\nonumber\\
&=&z_0
-\frac{2\piup\rho}{3\kB T}
\int_0^{\infty}
\frac{\dd u_p(r)}{\dd r}
g_0(r)r^3\dd r+\dots ,
\label{EoSsplit}
\end{eqnarray}
where $z_0$ is the compressibility factor of the reference system. Similarly, for the configurational contribution to the energy,
\begin{equation}
\beta E/N
=\beta E_0/N + 2\piup\beta\rho
\int_0^{\infty}
u_p(r)
[g_0(r)+\dots]r^2\dd r ,
\label{energy}
\end{equation}

These expressions immediately show that it is the structure of the reference system that is of primary importance. If the structure of the reference fluid is similar, or nearly identical, to that of the full system, the perturbation $g_p=g-g_0$ is small. In that case, the zeroth-order approximation should already provide a good description, and the perturbation expansion should converge rapidly. Thus, a suitably chosen reference system can yield accurate results with only a low-order expansion.

\begin{figure}[!t]
	\centering
	\includegraphics[width=0.7\textwidth]{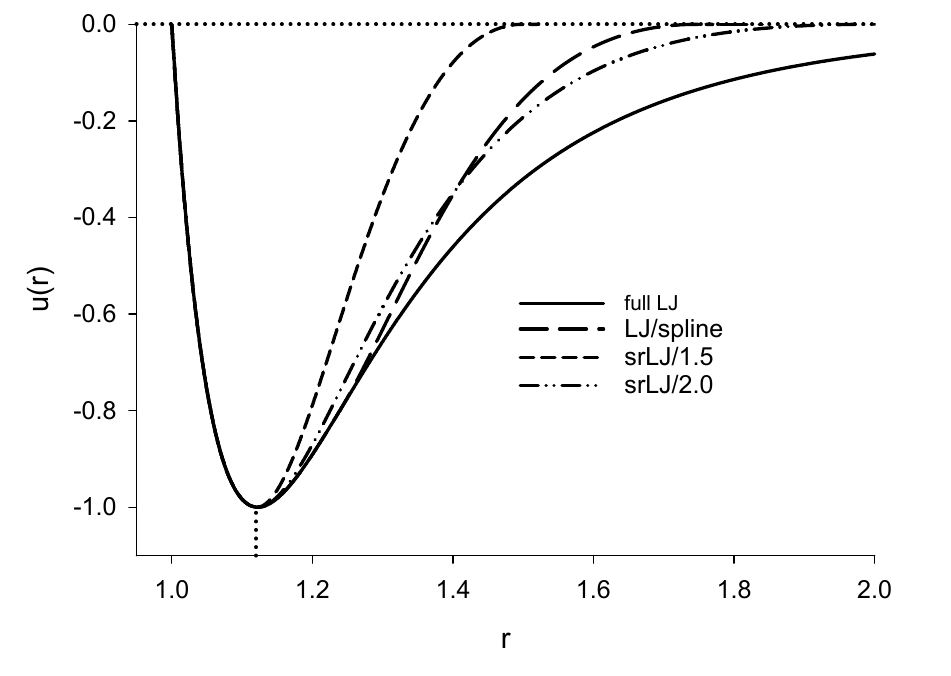}
	\caption{ {The Lennard-Jones potential and its
                     switched-off modifications.}}
	\label{umodif}
\end{figure}

As the prototypical realistic interaction model for simple fluids, we consider henceforth the LJ potential,
\begin{equation}
u_{\LJ}(r)=4\epsilon\left[\left(\frac{\sigma}{r}\right)^{12}-\left(\frac{\sigma}{r}\right)^6\right],
\end{equation}
where $\epsilon$ denotes the depth of the potential well and $\sigma$ is the characteristic length scale; see figure~\ref{umodif}. Throughout this paper, dimensionless units are used, with $\epsilon/\kB=1$ and $\sigma=1$.

To smoothly switch off the potential, we use the switching function
\begin{equation}
      S(r;R_1,R_2)
      =
      \begin{cases}
        0 & {\text{for}}\,\,\, r<R_1\,, \cr
        {(r-R_1)^2 (3R_2-R_1-2r)/ (R_2-R_1)^3} & {\text{for}} \,\,\,R_1<r<R_2\,, \cr
        1 & {\text{for}}\,\,\, r>R_2\,, \cr 
 \end{cases}
\label{switch}
\end{equation}
which smoothly reduces the interaction to zero over a finite interval $(R_1,R_2)$.
The corresponding short-range LJ potential is then defined as
\begin{equation}
u_{\rm srLJ}(r) = [1-S(r)]u_{\LJ}(r).
\label{srLJ}
\end{equation}
In figure~\ref{umodif} we compare the full LJ potential with several of its short-range variants, denoted as srLJ/range.
Simulations were carried out both in NVT and NPT ensembles with  1728 particles.
The equation of state was determined from the simulations in an NPT ensemble using the virtual volume changes, $\Delta V$, according to
\begin{equation}
z\equiv \frac{\beta P}{\rho}= 1 - \frac{6}{\piup\rho}\Big\langle\frac{\dd U}{\dd V}\Big\rangle,
\end{equation}
Following the standard recommendation, $\Delta V$ was chosen as $V/1000$, yielding an estimated numerical error of the order of $10^{-6}$.
For the full LJ fluid, we use the equation of state of Kolafa and Nezbeda \cite{KN-EoS}, which remains the most accurate representation available to date \cite{Hasse}.

\section{Results and discussion}

When deriving his equation of state, van der Waals did not refer to any specific intermolecular interaction and hence neither statistical physics tools. Nonetheless, his intuitive way of thinking did correspond to the perturbed equation (\ref{EoSsplit}).
He tried to amend the equation for ideal gas using molecular arguments.
He recognized the volume exclusion and cohesion as two essential contributions to the system non-ideality.
In the language of statistical mechanics, volume exclusion can be identified with the repulsive forces while the attractive interaction is responsible for cohesion.
As it is seen from figure~\ref{umodif}, the repulsive part of the interaction is very steep short-range. It is thus a plausible approximation to approximate it by the interaction between hard spheres, the first term in (\ref{EoSsplit}). As for the second term, van der Waals accepted that the molecules interact among themselves. As a simplest approximation, molecules produce a certain uniform background field in which they move. This assumption corresponds to the setting $g(r)\approx 1$. Since the hard spheres do not contribute to energy, the integral in equation~(\ref{energy}) can be immediately evaluated and we then get the resulting expression
\begin{equation}
z_{\rm vdW} = z_{\HS} - \beta a\rho,
\label{zvdW}
\end{equation}
which is the famous vdW equation.
This equation captures, qualitatively, the properties of fluids but quantitatively is quite off.
All further (semi)empirical considerations focussed on the second term in (\ref{zvdW}) leaving the first term intact, in theoretical considerations both terms must be considered. Specifically, the examined equation of state has the form
\begin{equation}
z=z_{\rm srLJ} +z_p
\label{zp}
\end{equation}
with the focus on $z_p$.

To cover a broad range of thermodynamic conditions and examine the dependence of the pressure and energy on both the switching range and the thermodynamic state, two sets of simulations were performed. As discussed above, the entire repulsive part of the interaction was retained in all simulations, while the attractive contribution was incorporated progressively into the short-range reference potential by extending the switching range up to $R_2=4$, i.e., well beyond the first coordination shell.

In addition to these cases, for completeness and comparison, we also consider the short-range LJ/spline fluid, with $R_1$ set to the inflection point, $R_{\rm infl}=(26/7)^{1/6}\approx 1.24$, and a switching range of 0.5.

\begin{figure}[hb!]
	\centering
	\includegraphics[width=0.7\textwidth]{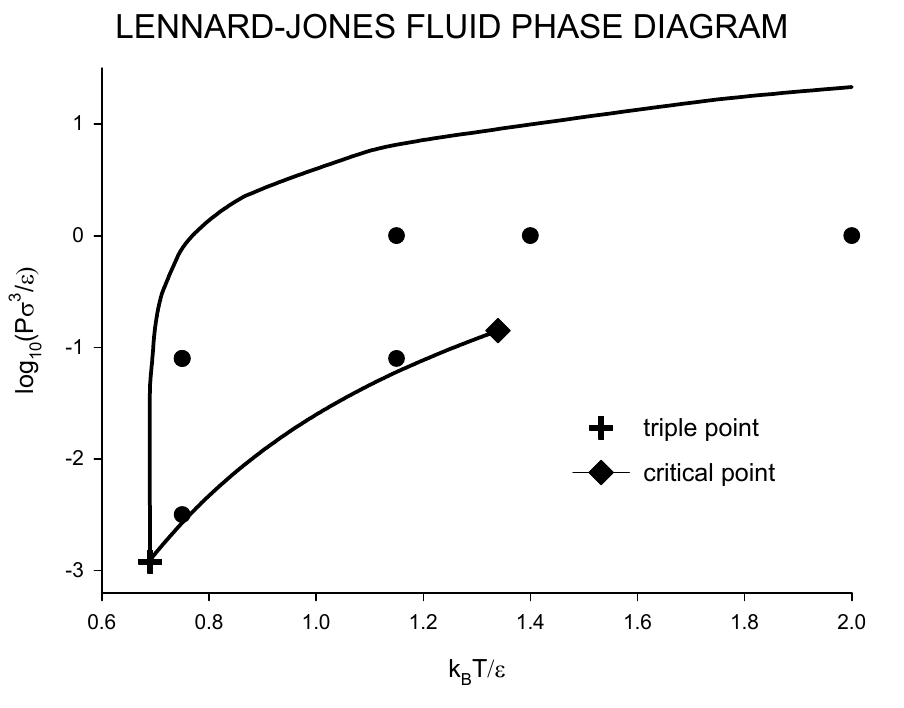}
	\caption{{The Lennard-Jones fluid phase diagram with the state points considered (filled circles).}}
	\label{diagr}
\end{figure}

First, six representative state points were selected to cover both the vicinity of the triple point and the supercritical region (see figure~\ref{diagr}). The corresponding thermodynamic conditions are listed in table~\ref{tab-points}.

\begin{table}[htbp]
	\caption{{The thermodynamic state points considered.}}
	\begin{center}	
	\begin{tabular}{ccc}
       $\kB T/\epsilon$  & $\log_{10}$P & $\rho$  \\ \hline
  0.75  &  $-2.5$ &  0.8219  \\
        &  $-1.1$ & 0.8288   \\
  1.15  &  $-1.1$ & 0.61245   \\
        &    0  & 0.7508   \\
  1.4   &    0  & 0.6595   \\
  2.0   &    0  & 0.4843   \\
\hline
	\end{tabular}
		\label{tab-points}
	\end{center}
\end{table}
\begin{table}[htbp]
	\caption{{The internal energy of the short range Lennard-Jones fluid in dependence on the switching range at the state points considered. Numbers in parentheses correspond to the LJ/spline fluid.}}
	\vspace{0.2cm}
	\begin{center}	
		\begin{tabular}{cccccccc}
			\hline
			&  switching range  & 1.12 & 1.5 & 2.0 & 2.5 & 4 & full LJ \\
			$\kB T/\epsilon$    &  $\log_{
				10}$P   & & & U/N   & & &  \\ \hline
			0.75 & $-1.1$ & $-2.01$  & $-3.48$  & $-4.18$ & $-4.62$ &$-5.29$ & $-5.92$ \\
			&      &    & &$(-4.16)$ \\
			1.15 & $-1.1$ & $-1.01$  & $-2.01$  & $-2.87$ & $-3.24$ & $-3.75$ & $-4.22$ \\
			&      &    & &$(-2.84)$ \\
			&  0   & $-1.316$ & $-2.75$  & $-3.50$ & $-3.93$ & $-4.55$ & $-5.11$ \\
			&      &    & &$(-3.46)$ \\
			1.4  &  0   &$-0.95$ & $-2.26$  & $-2.98$ & $-3.38$ & $-3.95$ & $-4.45$ \\
			&      &    & &$(-2.94)$ \\
			2.0  &  0   &$-0.43$ & $-1.36$  & $-1.95$ & $-2.26$ & $-2.68$  & $-3.05$ \\
			&      &    & &$(-1.90)$ \\
			\hline
		\end{tabular}
		\label{tab-U}
	\end{center}
\end{table}
\begin{figure}[h!]
	\centering
	{\includegraphics[width=0.5\linewidth]{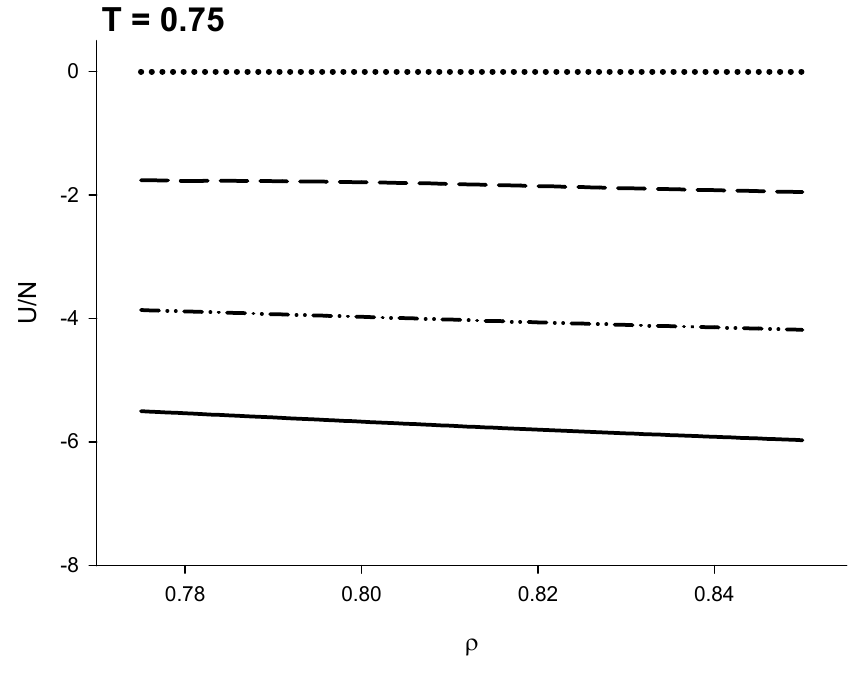}}~
	{\includegraphics[width=0.5\linewidth]{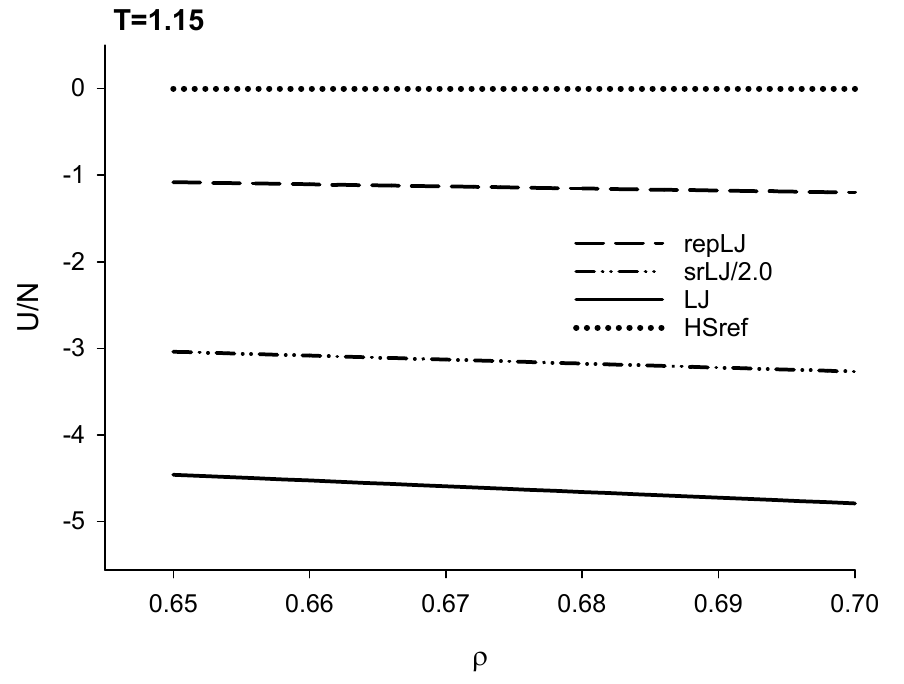}}
	\caption{{Comparison of energies of the Lennard-Jones liquid models along the subcritical isotherms.}}
	\label{EatT}
\end{figure}

\begin{figure}[h!]
	\centering
	{\includegraphics[width=0.5\linewidth]{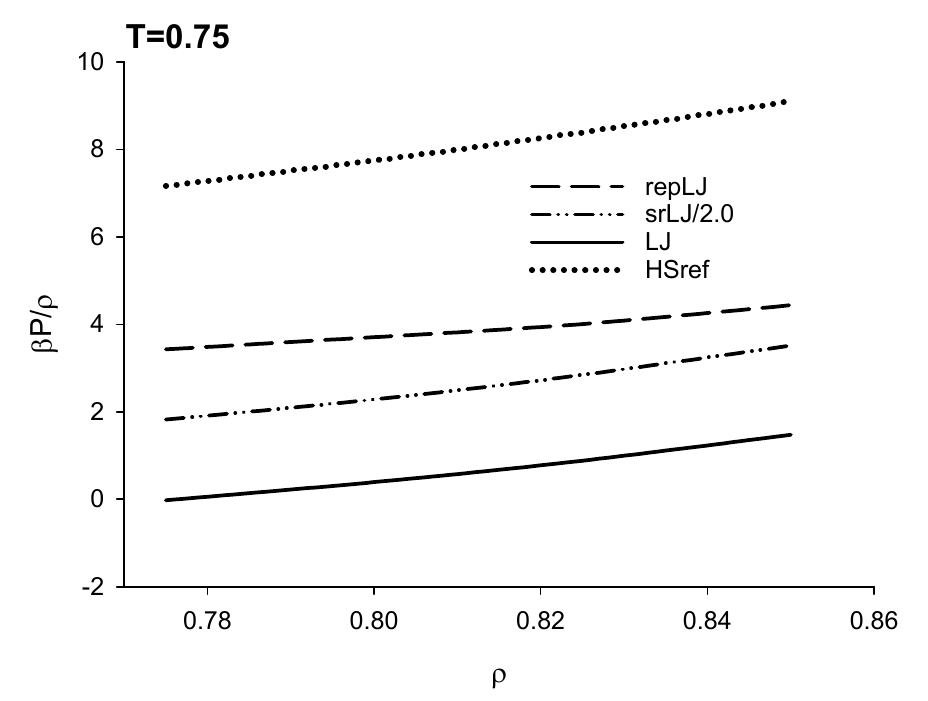}}~
	{\includegraphics[width=0.5\linewidth]{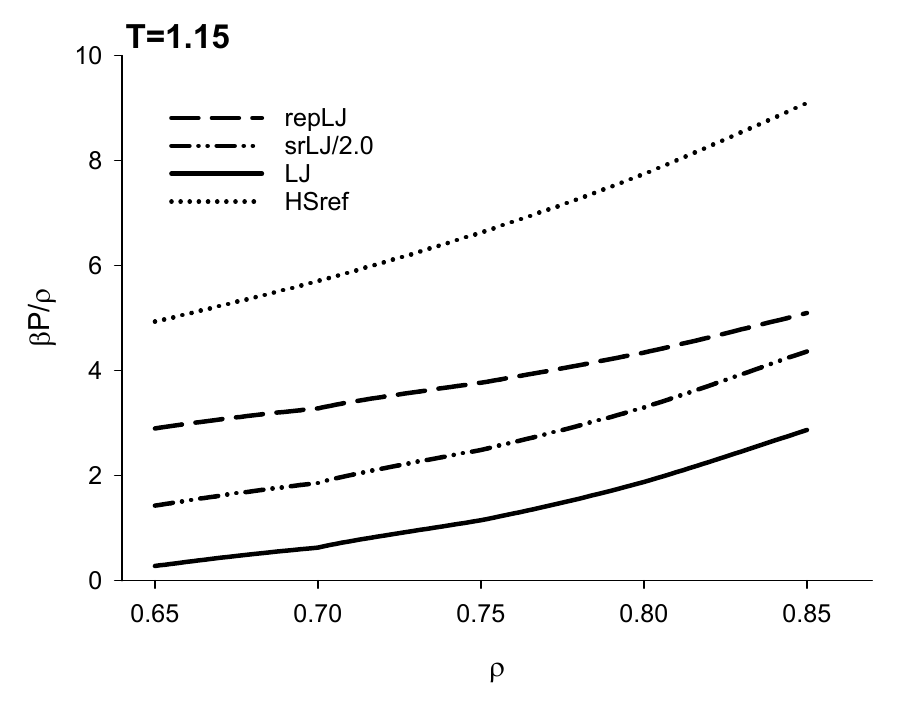}}
	\caption{{The same as figure \ref{EatT} for the compressibility factor.}}
	\label{zatT}
\end{figure}

\begin{figure}[h!]
	\centering
	{\includegraphics[width=0.5\linewidth]{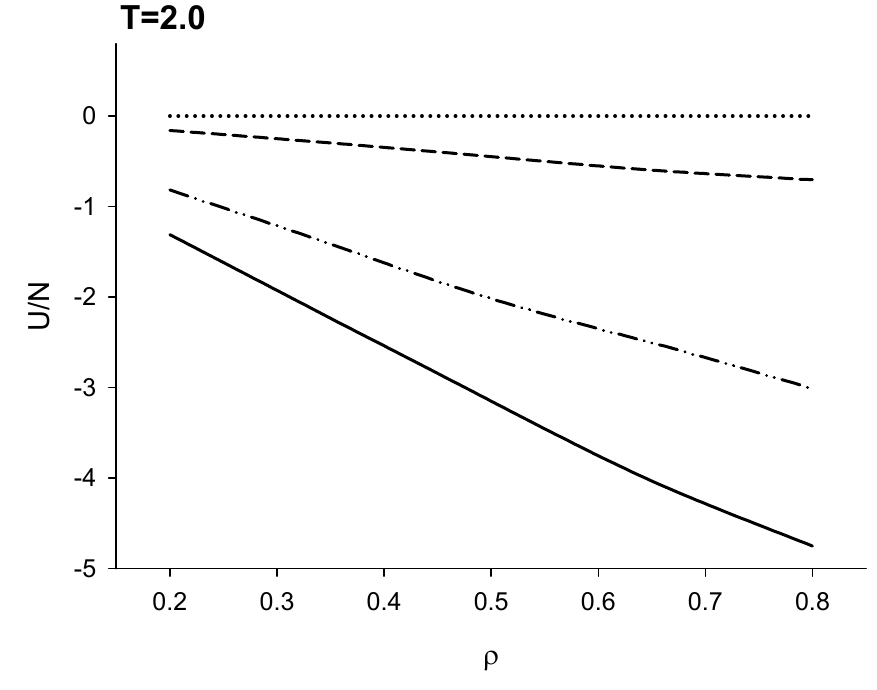}}~
	{\includegraphics[width=0.5\linewidth]{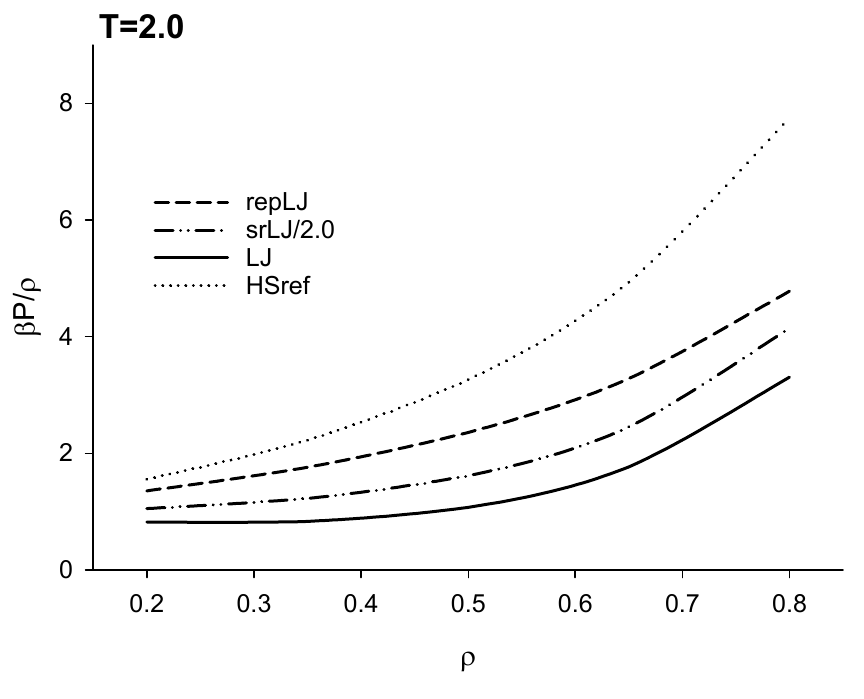}}
	\caption{{Energy (left) and pressure (right) of the supercritical Lennard-Jones models in dependence on density at $T=2.0$.}}
	\label{T2.0}
\end{figure}

The switching function contains two parameters, $R_1$ and $R_2$. There is no rigorous procedure for determining their values, and the choice of the switching range must therefore be guided by physical considerations. At the same time, it should allow the development of an analytical theory for the reference fluid (in a potential perturbation theory of srLJ fluid). Since any choice of $R_1$ beyond $r_{\rm min}$ would be essentially arbitrary, we set
$R_1 \equiv R_{\rm core}=r_{\rm min}$ and vary only the upper limit of the switching region, $R_2$. Several values of $R_2\equiv R_{\rm range}$ are considered.

The commonly used hard-sphere reference makes no contribution to the internal energy, thereby placing a substantial burden on the perturbation terms. The internal energy is therefore the quantity of primary interest in the present study, as it directly reflects the extent to which the srLJ reference model accounts for the energetic contribution of the full interaction.

The results for a series of $R_{\rm range}$ values are presented in table~\ref{tab-U}. At the lower temperature, the densities corresponding to the two pressures considered are very similar, and the resulting differences in the internal energy are within the simulation uncertainty. Consequently, only the results for the higher density are reported. For completeness and comparison, the table also includes the results for the LJ/spline model.
As expected, the internal energy approaches that of the full LJ fluid as the switching range $R_2$ increases, although the convergence is relatively slow. Even for $R_2=4$, the difference remains approximately 11 per cent. For $R_2=2$, the results are virtually identical to those of the LJ/spline model and recover about 70 per cent of the total attractive energy. This level of agreement is encouraging.
Moreover, the choice $R_2=2$ encompasses the entire first coordination shell and is therefore adopted in the subsequent simulations.

The second set of simulations was carried out using a fixed switching range, $R_{\rm range}=2.0$. Its purpose was to compare two perturbation expansions: one based on the conventional purely repulsive reference and the other one on a short-range reference incorporating the entire first coordination shell ($R_2=2.0$).

Since equations of state are commonly expressed as functions of temperature and density, the simulations were performed along three representative isotherms: a low-temperature isotherm, a subcritical isotherm, and a supercritical isotherm. The corresponding results are shown in figures~\ref{EatT}--\ref{T2.0}. For comparison, these figures also include results for the pure hard-sphere reference fluid, which, within the perturbation framework, serves as an approximation to the purely repulsive reference model.

A comparison of the subcritical (figures~\ref{EatT} and \ref{zatT}) and supercritical (figure~\ref{T2.0}) results reveals qualitative differences in the behavior of both the internal energy and the pressure in the subcritical and supercritical regions. In the subcritical region, the curves are nearly parallel, indicating that the differences between the short-range and full LJ models remain approximately constant. This behavior can be attributed to the dense packing of molecules in the liquid phase. Because the liquid is nearly incompressible, the density changes only over a relatively narrow range. Consequently, the local molecular environment, and hence the contribution of the longer-range attractive interactions to the internal energy, changes only weakly with density.%

By contrast, the supercritical isotherm spans a much broader density range, extending from a dilute gas to a highly compressed fluid, and the thermodynamic properties vary accordingly. Although the differences between the short-range and full LJ models increase somewhat with density, they exhibit essentially the same trend throughout the entire range. Consequently, while the analytical representation of the correction terms may become somewhat more involved, this should not pose a significant obstacle to practical applications.

\section{Conclusions}

In the Introduction, we questioned whether perturbation equations of state based on a hard-sphere reference system can describe the thermodynamic properties of the Lennard-Jones (LJ) fluid both accurately and simply. As a potential solution, and in contrast to previous approaches, we propose a reference model consisting of the entire repulsive part of the LJ potential together with a fraction of its attractive contribution.

Although the idea of incorporating attractive interactions into the reference system is not new, the present approach combines the original repulsive potential with a short-range attractive contribution that is gradually switched off. This reference model should remain amenable to available low-order perturbation theories, such as the Barker–Henderson theory, while providing a substantially improved representation of the full LJ fluid. Our molecular simulations show that, in the subcritical region, the differences in both energy and pressure between the proposed reference and the full LJ systems are nearly constant, whereas in the supercritical region they become simple functions of the thermodynamic state, primarily the density. These observations suggest that analytical expressions for the corresponding correction terms should be relatively straightforward to develop. Whether this expectation can indeed be fulfilled remains the subject of ongoing research.

Nevertheless, as a first step toward deriving a theoretical equation of state for the full LJ fluid, the immediate priority is to develop an accurate yet simple theory for the proposed short-range reference model.

\ukrainianpart
	\title{Повністю молекулярне рівняння стану простих рідин та його практичне застосування: незавершене теоретичне завдання}
\author[І. Незбеда]{І. Незбеда}
\address{
	Факультет природничих наук, Університет Й. Е. Пуркіне, 400 96 Усті над Лабем, Чеська Республіка}

\makeukrtitle
\begin{abstract}
	Попри значні зусилля, спрямовані на отримання рівняння стану для флюїдів Леннард-Джонса, досі не виведено співвідношення, яке було б водночас \textit{точним} і практично \textit{застосовним} (тобто відносно простим) та ґрунтувалося б на фундаментальних фізичних принципах.	Для досягнення задовільної точності в рамках теорії збурень необхідно вводити поправкові члени, обчислення яких є доволі трудомістким. Щоб зменшити домінуючий внесок сил притягання, зберігаючи при цьому простоту моделі, розглядають короткосяжні складові потенціалів, які частково враховують притягальну взаємодію.
	Було проведено комп’ютерне моделювання з використанням різних діапазонів перемикання потенціалу; основну увагу при цьому приділяли різниці значень енергії та тиску між еталонною та повною моделями. Виявилося, що ці різниці є дуже простими функціями густини, а отже, їх можна досить точно оцінити, не докладаючи значних зусиль. Водночас вони залишаються достатньо простими для теоретичного аналізу, що в перспективі може привести до створення цілком теоретичного й відносно простого рівняння стану (на основі теорії збурень) для опису термодинамічних властивостей філюїдів Леннард-Джонса.
	\keywords флюїд Леннарда-Джонса, теорія збурень, базисна модель з короткодією
\end{abstract}

\lastpage
\end{document}